\documentclass[aps,pre,reprint,showkeys,superscriptaddress,amsmath,amssymb]{revtex4-2}

\usepackage{graphicx}
\usepackage{bm}
\usepackage[colorlinks=true,linkcolor=blue,citecolor=blue,urlcolor=blue]{hyperref}

\newcommand{\Khat}{\hat K}
\newcommand{\avg}[1]{\left\langle #1\right\rangle}

\begin{document}

\title{Minimal kernel for nonlocal pattern formation in population dynamics}

\author{Mario I. Simoy}

\affiliation{Consejo Nacional de Investigaciones Cient\'{\i}ficas y T\'ecnicas (CONICET), Argentina}
\affiliation{Universidad Nacional del Centro de la Provincia de Buenos Aires, Facultad de Cs. Exactas, Instituto ECOSISTEMAS, Tandil, 7000, Argentina}
\affiliation{Universidad Nacional del Centro de la Provincia de Buenos Aires, Facultad de Cs. Exactas, Instituto PLADEMA, Tandil, 7000, Argentina}

\author{Marcelo N. Kuperman}
\email{kuperman@cab.cnea.gov.ar}

\affiliation{Consejo Nacional de Investigaciones Cient\'{\i}ficas y T\'ecnicas (CONICET), Argentina}
\affiliation{Instituto Balseiro, Universidad Nacional de Cuyo, 8400 S. C. de Bariloche, Argentina}
\affiliation{Física Estadística e Interdisciplinaria, Centro Atómico Bariloche, Comisión Nacional de Energía Atómica (CNEA), 8400 S. C. de Bariloche, Argentina}

\begin{abstract}
We study the nonlocal Fisher--KPP equation with the simplest competition kernel we could conceive, made of three Dirac deltas that represent the competition of an individual with itself and with the individuals located at fixed distances ahead and behind. Patterns can form only when both interaction distances exceed about five diffusion lengths, and an explicit parametrization of the marginal curve shows that the unstable region consists of resonance tongues with parabolic tips. When the two distances differ, the patterns drift without any advection. Two exact identities relate the mean density and the drift velocity to the pattern profile, and a weakly nonlinear analysis gives the amplitude and the velocity near onset. Simulations confirm these results and show coexisting patterns that drift in opposite directions, as well as patterned regions that attach to, lag behind or recede from an invasion front.
\end{abstract}


\maketitle

\section{Introduction}

Reaction--diffusion models with nonlocal interactions describe populations whose individuals compete for resources over a finite range~\cite{murray,britton1990,gourley2000,fuentes2003,fuentes2004,clerc2005,maruvka2006,pigolotti2007,genieys2006,berestycki2009,piva2021}. The most studied example is the nonlocal Fisher--Kolmogorov--Petrovsky--Piskunov (FKPP) equation
\begin{equation}
\partial_t u = D\,\partial_x^2 u + u\left(a - b\int K(y-x)\,u(y,t)\,dy\right),
\label{eq:nlfkpp}
\end{equation}
in which a convolution with a competition kernel $K$ replaces the logistic saturation of the classical FKPP equation~\cite{fisher1937,kpp1937}. When the Fourier transform $\Khat$ of the kernel takes negative values, the homogeneous state loses stability and the population arranges itself in a stationary periodic array of clusters~\cite{fuentes2003,fuentes2004,pigolotti2007,genieys2006}. A Gaussian kernel, whose transform is positive, never produces patterns, while flatter kernels, such as top-hat functions, do~\cite{fuentes2003,pigolotti2007}. For these extended kernels the nonlinear regime is accessible almost only through simulations.

Delay equations offer a useful comparison. There, the simplest memory kernel, a single Dirac delta, already produces oscillations: the delayed logistic equation of Hutchinson, $\dot u = u[1-u(t-\tau)]$, undergoes a Hopf bifurcation at $\tau=\pi/2$~\cite{hutchinson1948,murray,ruan2006}. The spatial counterpart of this result raises the question that we address here: which is the simplest competition kernel able to produce spatial patterns, and does its simplicity allow us to go beyond the linear stability analysis?

To answer it, we consider kernels made of Dirac deltas, i.e., point interactions of an individual with itself and with the individuals located at fixed distances ahead of and behind it. The delta is the limiting case of kernels concentrated at a nonzero distance, which have the most negative Fourier transforms. Interactions of this type appear whenever a process acting at a characteristic distance mediates the competition, and that distance often depends on direction. A tree shades neighbors at a distance set by its height and by the solar elevation, and only on the side opposite to the sun. Runoff makes plants on a slope compete mostly with their uphill neighbors, and the resulting vegetation bands migrate upslope at a few decimeters per year~\cite{deblauwe2012}. When the two distances differ the kernel is asymmetric. Hasik \emph{et al.}~\cite{hasik2016} studied the effect of asymmetric kernels on the traveling fronts of the nonlocal FKPP equation, and for asymmetric dispersal kernels the rightward and leftward spreading speeds differ~\cite{jin2026}. Here we show that the patterns themselves drift.

It is not our intention to describe a particular ecological system. Our more modest goal is to show how much of the behavior of the nonlocal FKPP equation a minimal kernel can explain, and how far analytical results can go. We obtain exact thresholds and an explicit construction of the region where patterns exist, two exact identities valid in the fully nonlinear regime, and a weakly nonlinear description of the amplitude and the drift velocity. Numerical simulations confirm these results and allow us to explore states with more than one unstable band and the invasion of empty space.

\section{The model}
\label{sec:model}

We consider Eq.~(\ref{eq:nlfkpp}) in one spatial dimension with the kernel
\begin{equation}
K(s) = \frac{1}{3}\left[\delta(s) + \delta(s-\alpha) + \delta(s+\beta)\right], \qquad \alpha,\beta\ge 0,
\label{eq:kernel}
\end{equation}
so that
\begin{multline}
\partial_t u = D\,\partial_x^2 u \\
+ u\left\{a - \frac{b}{3}\left[u(x,t)+u(x+\alpha,t)+u(x-\beta,t)\right]\right\}.
\label{eq:model_dim}
\end{multline}
An individual at $x$ competes with the individuals at its own location, with those a distance $\alpha$ ahead (in the positive $x$ direction) and with those a distance $\beta$ behind. The kernel is normalized, so the homogeneous equilibrium is $u_0=a/b$, as in the logistic model, and it is symmetric only when $\alpha=\beta$.

With $\tilde x = x\sqrt{a/D}$, $\tilde t = a t$ and $\tilde u = b u/a$, and dropping the tildes, Eq.~(\ref{eq:model_dim}) becomes
\begin{equation}
\partial_t u = \partial_x^2 u + u\left[1 - (K*u)\right],
\label{eq:model}
\end{equation}
with $(K*u)(x,t)=\frac{1}{3}\left[u(x,t)+u(x+\alpha,t)+u(x-\beta,t)\right]$ and the distances measured in units of the diffusion length $\ell=\sqrt{D/a}$. The model therefore depends only on $\alpha$ and $\beta$, and the homogeneous state is $u_0=1$. Equation~(\ref{eq:model}) is invariant under the reflection $x\to-x$ combined with the exchange $\alpha\leftrightarrow\beta$, so we only need to describe the case $\alpha\le\beta$. All quantities below are dimensionless.

\section{Linear stability analysis}
\label{sec:linear}

\begin{figure}[t]
\includegraphics[width=\columnwidth]{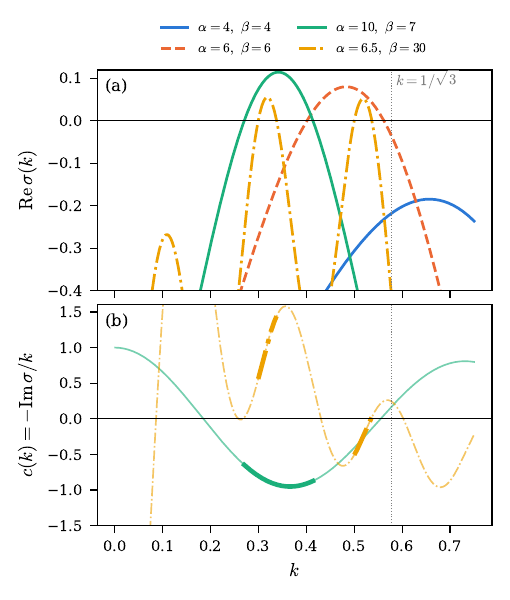}
\caption{(a) Growth rate $\mathrm{Re}\,\sigma(k)$, Eq.~(\ref{eq:resigma}). The homogeneous state is stable for $\alpha=\beta=4$; the other cases have one or two bands of unstable modes, all with $k<1/\sqrt3$ (dotted line). (b) Phase velocity $c(k)$, Eq.~(\ref{eq:clin}), for the two asymmetric cases of panel (a); thick segments: unstable modes. For $\alpha=6.5$, $\beta=30$ the two unstable bands travel in opposite directions.}
\label{fig:disp}
\end{figure}

We perturb the homogeneous state, $u = 1 + \epsilon\, e^{ikx+\sigma t}$. Since $K*e^{ikx} = \Khat(k)\,e^{ikx}$ with
\begin{equation}
\Khat(k) = \frac{1}{3}\left(1 + e^{ik\alpha} + e^{-ik\beta}\right),
\label{eq:Khat}
\end{equation}
we obtain the dispersion relation
\begin{equation}
\sigma(k) = -k^2 - \Khat(k),
\label{eq:disp}
\end{equation}
with
\begin{align}
\mathrm{Re}\,\sigma(k) &= -k^2 - \frac{1}{3}\left[1+\cos(k\alpha)+\cos(k\beta)\right], \label{eq:resigma}\\
\mathrm{Im}\,\sigma(k) &= -\frac{1}{3}\left[\sin(k\alpha)-\sin(k\beta)\right]. \label{eq:imsigma}
\end{align}
Since $\sigma(0)=-1$, uniform perturbations always decay. A perturbation evolves as $\epsilon\, e^{\mathrm{Re}\,\sigma(k)\, t}\, e^{ik[x - c(k)\, t]}$: the real part of $\sigma$ sets its growth, and the imaginary part, which vanishes only for a symmetric kernel, makes it travel with the phase velocity
\begin{equation}
c(k) = -\frac{\mathrm{Im}\,\sigma(k)}{k}=\frac{\sin(k\alpha)-\sin(k\beta)}{3k}.
\label{eq:clin}
\end{equation}
Figure~\ref{fig:disp} shows both quantities for representative values of $\alpha$ and $\beta$.

\subsection{Pattern formation}
\label{sec:region}

Patterns form when $\mathrm{Re}\,\sigma(k)>0$ for some $k>0$, i.e., when
\begin{equation}
3k^2 + 1 + \cos(k\alpha) + \cos(k\beta) < 0 .
\label{eq:cond}
\end{equation}
The boundary of the unstable region is the marginal curve, where $\max_k\mathrm{Re}\,\sigma=0$. At a marginal point the critical wave number $k_c$ satisfies
\begin{equation}
\begin{aligned}
&3k_c^2+1+\cos(k_c\alpha)+\cos(k_c\beta)=0,\\
&6k_c-\alpha\sin(k_c\alpha)-\beta\sin(k_c\beta)=0,
\end{aligned}
\label{eq:marginal}
\end{equation}
and must be a global maximum of $\mathrm{Re}\,\sigma$. Several exact results follow from these equations.

The first one is a bound on the wavelength. Since $1+\cos(k\alpha)+\cos(k\beta)\ge -1$, Eq.~(\ref{eq:cond}) requires $k<1/\sqrt3$, so patterns have wavelengths larger than $2\pi\sqrt3\,\ell\simeq 10.9\,\ell$, whatever the interaction distances.

The interaction distances have a lower bound too. For a given $\alpha$, the left-hand side of Eq.~(\ref{eq:cond}) is never smaller than $3k^2+\cos(k\alpha)$, the value it takes when $\cos(k\beta)=-1$, and this function becomes negative only if $\alpha>\alpha^*$. The threshold $\alpha^*$ follows from the tangency conditions $3k^2+\cos(k\alpha)=0$ and $6k=\alpha\sin(k\alpha)$, which with $\theta=k\alpha$ reduce to
\begin{equation}
\theta\tan\theta = -2,\qquad \alpha^* = \sqrt{\frac{6\theta^*}{\sin\theta^*}},
\label{eq:alphastar}
\end{equation}
where $\theta^*\simeq 2.4587$ is the root in $(\pi/2,\pi)$, so that $\alpha^*\simeq 4.835$. By symmetry, pattern formation requires
\begin{equation}
\min(\alpha,\beta) > \alpha^* \simeq 4.835 .
\label{eq:necessary}
\end{equation}
This condition is necessary but not sufficient, and the bound becomes sharp only at the points $(\alpha^*,\beta_n)$, with $\beta_n=(2n+1)\pi\alpha^*/\theta^*$ ($\beta_0\simeq 6.18$, $\beta_1\simeq18.53$, $\beta_2\simeq30.89,\ldots$), and at their mirror images. For the symmetric kernel, $\alpha=\beta=\lambda$, the tangency conditions give instead $\theta\sin\theta=-1-2\cos\theta$ and $\lambda^2 = 3\theta/\sin\theta$, so the threshold is $\lambda_s\simeq 5.156$, with $k_c\simeq0.547$.

\begin{figure*}[t]
\includegraphics[width=\textwidth]{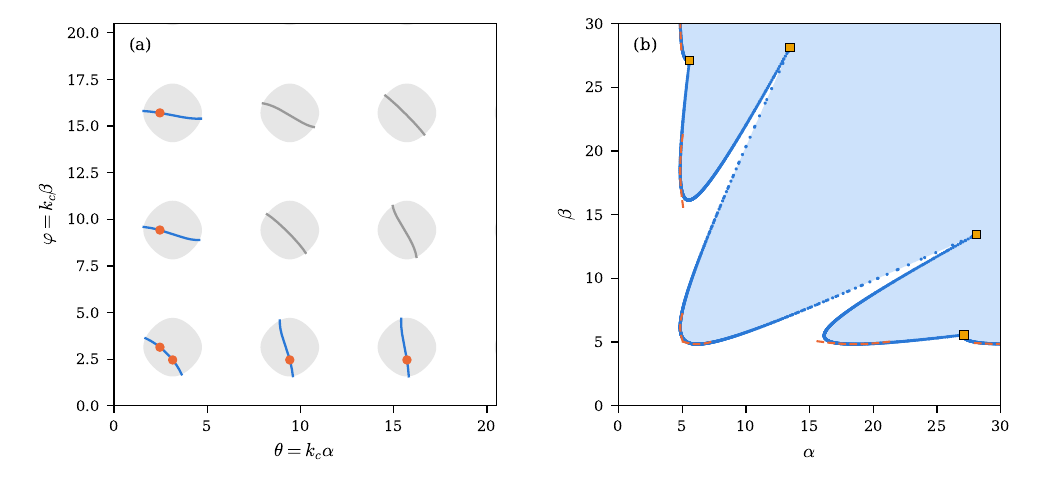}
\caption{Construction of the marginal curve. (a) Curve~(\ref{eq:phasecurve}) in the plane of the phases $\theta=k_c\alpha$ and $\varphi=k_c\beta$, within the cells where $1+\cos\theta+\cos\varphi<0$ (shaded). Blue: arcs that bound the unstable region; gray: arcs that map into its interior. Dots: $(\theta^*,(2n+1)\pi)$ and its mirror images. (b) Image of the arcs under Eq.~(\ref{eq:param}) where $k_c$ is a global maximum of $\mathrm{Re}\,\sigma$ (blue), over the unstable region (shaded). Dashed: parabolic tips, Eq.~(\ref{eq:parabola}). Squares: corners where two bands are simultaneously critical.}
\label{fig:tongues}
\end{figure*}

These special cases are part of a general construction of the marginal curve. Writing Eqs.~(\ref{eq:marginal}) in terms of the phases $\theta=k_c\alpha$ and $\varphi=k_c\beta$, and eliminating $k_c$, we obtain a curve that contains no parameter,
\begin{equation}
\theta\sin\theta+\varphi\sin\varphi+2\left(1+\cos\theta+\cos\varphi\right)=0,
\label{eq:phasecurve}
\end{equation}
restricted to $1+\cos\theta+\cos\varphi<0$. Each of its points gives a point of the marginal curve through
\begin{equation}
k_c=\sqrt{-\frac{1+\cos\theta+\cos\varphi}{3}},\qquad \alpha=\frac{\theta}{k_c},\qquad \beta=\frac{\varphi}{k_c}.
\label{eq:param}
\end{equation}
The restriction confines the phases to disjoint cells centered at $((2m+1)\pi,(2n+1)\pi)$, where both cosines are close to $-1$, and Eq.~(\ref{eq:phasecurve}) has one arc in each cell [Fig.~\ref{fig:tongues}(a)]. Equation~(\ref{eq:param}) maps each arc onto one branch of the marginal curve [Fig.~\ref{fig:tongues}(b)]. For $\alpha,\beta\le32$ only the arcs of the cells $(0,n)$ and $(n,0)$ bound the unstable region, while the other arcs lie inside it, where another band grows faster. The arc $(0,0)$ bounds the main unstable region, and the arcs $(0,n)$ with $n\ge1$ give resonance tongues that emanate from $(\alpha^*,\beta_n)$.

Near $(\alpha^*,\beta_n)$ each branch is a parabola. Expanding $\max_k\mathrm{Re}\,\sigma$ around this point (Appendix~\ref{app:tongues}) we find
\begin{equation}
\alpha-\alpha^*\simeq C_n\,(\beta-\beta_n)^2,\qquad C_n=\frac{\alpha^*\,(2+\theta^{*2})}{4\,(6+3\theta^{*2}+\beta_n^2)},
\label{eq:parabola}
\end{equation}
with $C_0\simeq0.156$, $C_1\simeq0.0265$ and $C_2\simeq0.0099$, so the tips of the higher tongues are wider. Since the tongues are tilted, the deviation from the exact curve grows linearly with $|\beta-\beta_n|$, from $1$--$2\%$ at $|\beta-\beta_n|=0.05$ to $5$--$14\%$ at $|\beta-\beta_n|=0.4$.

Consecutive branches meet at corners where two bands become critical simultaneously. The stable window between the main region and the first tongue closes at $(13.46,28.10)$, and the windows between consecutive tongues close at $(5.57,27.12)$, $(5.13,38.49)$, $(4.99,50.45),\ldots$, approaching the line $\alpha=\alpha^*$. Apart from the strips $\min(\alpha,\beta)<\alpha^*$, all stable regions are therefore bounded. This explains why, along a line of constant $\alpha$ slightly above $\alpha^*$, patterned and homogeneous states alternate: for $\alpha=5$, patterns exist only for $\beta\in(5.37,7.45)$, $(16.72,21.76)$, $(27.96,36.18)$ and $\beta>39.17$. The largest corner gives a sufficient condition that complements Eq.~(\ref{eq:necessary}): the homogeneous state is unstable whenever
\begin{equation}
\min(\alpha,\beta)>\alpha^{**}\simeq13.46,
\label{eq:sufficient}
\end{equation}
which we checked numerically for distances up to $80$.

The same procedure applies to a single shifted delta, $K(s)=\delta(s-\alpha)$, which has no local term. Then $\mathrm{Re}\,\sigma=-k^2-\cos(k\alpha)$ and the threshold is $\alpha_c=\alpha^*/\sqrt3\simeq2.79$. This is the minimal kernel that destabilizes the homogeneous state, and the self-competition of the three-delta kernel raises its threshold by a factor $\sqrt3$. Without diffusion any $\alpha>0$ would destabilize the homogeneous state, so diffusion plays the role of the condition $\tau>\pi/2$ in Hutchinson's equation. Exploratory simulations (Appendix~\ref{app:numerics}) show that this kernel produces drifting patterns much more nonlinear than those of the three-delta kernel: for $\alpha=4$ the density varies between $10^{-5}$ and $70$. In the rest of the work we consider only the three-delta kernel.

\subsection{Pattern drift}
\label{sec:drift}

When $\alpha\neq\beta$ the unstable modes travel with the velocity $c(k)$ of Eq.~(\ref{eq:clin}). The drift is a consequence of the asymmetry of the kernel: a cluster competes with individuals at a distance $\alpha$ ahead and $\beta$ behind, so its two flanks are not suppressed equally. Growth then shifts toward one flank, and the cluster moves as a whole.
The sign of $c$ depends on the wave number as well as on the sign of $\alpha-\beta$, and two unstable bands may travel in opposite directions [Fig.~\ref{fig:disp}(b)]. When $\alpha=\beta$ the unstable modes do not drift and all the patterns we observed are stationary, although symmetry alone does not exclude traveling solutions arising from a spontaneous symmetry breaking.

To predict the drift of a developed pattern we evaluate $c(k)$ at the wave number $k_s$ that the system selects. Linear stability determines which modes grow, the nonlinear dynamics which saturated patterns are stable (e.g., within the Eckhaus band~\cite{crosshohenberg1993}), and the initial condition and the domain size which of them the system reaches. With a single unstable band and random initial conditions we usually find $k_s$ close to the most unstable wave number $k_m$, defined as the maximizer of $\mathrm{Re}\,\sigma(k)$. It is worth mentioning that $k_s$ is not a zero of $\mathrm{Re}\,\sigma$. A traveling ansatz $u=1+\epsilon\, e^{ik(x-ct)}$ in the linearized equation gives $\mathrm{Re}\,\sigma(k)=0$ together with Eq.~(\ref{eq:clin}), but this only describes marginal modes. A saturated pattern grows at $\mathrm{Re}\,\sigma(k_s)>0$ until the nonlinearity stops it, and its velocity receives nonlinear corrections that we compute in Sec.~\ref{sec:wnl}.

\section{Nonlinear analysis}
\label{sec:nonlinear}

\subsection{Exact integral identities}
\label{sec:identities}

We denote by $\avg{\cdot}$ the spatial average over a periodic domain or over one period of a pattern. Equation~(\ref{eq:model}) has the form $\partial_tu=\partial_x^2u+r(x,t)u$ with a bounded rate $r$, so it preserves positivity, and we consider positive solutions.

The first identity concerns the mean density. Dividing Eq.~(\ref{eq:model}) by $u$, averaging in space and using $\avg{K*u}=\avg{u}$, which follows from the normalization of $K$, we obtain
\begin{equation}
\frac{d}{dt}\avg{\ln u} = 1 - \avg{u} + \avg{(\partial_x \ln u)^2}.
\end{equation}
For stationary and rigidly traveling solutions $\avg{\ln u}$ is constant, and
\begin{equation}
\avg{u} = 1 + \avg{\left(\partial_x \ln u\right)^2} \;\ge\; 1,
\label{eq:mean}
\end{equation}
with equality only for the homogeneous state. Every nonhomogeneous stationary or traveling pattern thus has a mean density larger than the carrying capacity, and this holds for any normalized kernel. For other time-dependent solutions the same relation holds for long-time averages, provided they exist and $\avg{\ln u}$ stays bounded.

The second identity gives the velocity of a pattern that travels rigidly, $u=U(z)$ with $z=x-ct$. In this case Eq.~(\ref{eq:model}) reads $-cU' = U'' + U[1-(K*U)]$, and multiplying by $U'$ and averaging over one period we obtain
\begin{equation}
c = \frac{\avg{U\,U'\,(K*U)}}{\avg{U'^2}}.
\label{eq:cexact}
\end{equation}
For a single harmonic, $U=m+A\cos(kz)$, this expression reduces to Eq.~(\ref{eq:clin}) multiplied by $m$. The deviations from the linear velocity in the nonlinear regime are therefore due to the higher harmonics of the profile.

We can obtain a simple bound for the density of a stationary or rigidly traveling pattern. Let $x_m$ be a point where $U$ is maximal, so that $U'(x_m)=0$ and $U''(x_m)\leq 0$. At $x_m$ the Eq.~(\ref{eq:model}) for $u=U(x-ct)$, reduces to $U''=-U\,[1-(K*U)]$. Since $U''\le 0$ and $U>0$, we obtain $(K*U)(x_m)\leq 1$. On the other hand, the three terms of $K*U=\frac{1}{3}[\,U(x)+U(x+\alpha)+U(x-\beta)\,]$ are positive, so $(K*U)(x_m)\geq \frac{1}{3}U(x_m)$. Therefore $U_{\max}/3\leq 1$, that is,
\begin{equation}
  U_{\max}\le 3 .
\end{equation}

\subsection{Weakly nonlinear analysis}
\label{sec:wnl}

Close to threshold we write $u=1+v$, so that $\partial_t v = \partial_x^2 v - K*v - v\,(K*v)$, and expand
\begin{equation}
v = A(t)\,e^{ikx} + v_0(t) + B(t)\,e^{2ikx} + \text{c.c.} + \dots
\end{equation}
with $v_0, B = O(|A|^2)$. The mean mode and the second harmonic follow $A$ adiabatically,
\begin{equation}
v_0 = -2\,\mathrm{Re}\,\Khat(k)\,|A|^2,\quad B = -\frac{\Khat(k)\,A^2}{2\sigma(k)-\sigma(2k)}\equiv b_2A^2,
\label{eq:slaved}
\end{equation}
with $\sigma(k)$ evaluated at onset, and their feedback on the fundamental gives the Landau equation (Appendix~\ref{app:landau})
\begin{equation}
\frac{dA}{dt} = \sigma(k)\,A - g(k)\,|A|^2 A,
\label{eq:landau}
\end{equation}
with
\begin{equation}
g(k) = -2\,\mathrm{Re}\,\Khat(k)\left[1+\Khat(k)\right] + b_2\left[\Khat(k)^* + \Khat(2k)\right].
\label{eq:g}
\end{equation}
When $\mathrm{Re}\,g>0$ the bifurcation is supercritical, and the saturated state has
\begin{align}
|A|^2 &= \frac{\mathrm{Re}\,\sigma(k)}{\mathrm{Re}\,g(k)}, \qquad \avg{u}-1 = v_0 = -2\,\mathrm{Re}\,\Khat(k)\,|A|^2, \label{eq:amp}\\
c_{\rm nl}(k) &= c(k) + \frac{\mathrm{Im}\,g(k)}{\mathrm{Re}\,g(k)}\,\frac{\mathrm{Re}\,\sigma(k)}{k}. \label{eq:cnl}
\end{align}
The amplitude grows as $\varepsilon^{1/2}$, with $\varepsilon=\mathrm{Re}\,\sigma(k)$ the distance to threshold, and the velocity correction is linear in $\varepsilon$.

We verified $g$ independently by computing exact traveling waves of Eq.~(\ref{eq:model}) with Newton's method (Appendix~\ref{app:numerics}), at $k=k_c$ and slightly inside the unstable region. As $\varepsilon\to0$, $|A|^2/\varepsilon$ and $[c-c(k_c)]k_c/\varepsilon$ converge to $1/\mathrm{Re}\,g$ and $\mathrm{Im}\,g/\mathrm{Re}\,g$ (Table~\ref{tab:landau}), with relative differences below $0.2\%$ at the smallest $\varepsilon$. We also evaluated $g$ at $334$ points of the marginal curve with $0<\alpha,\beta\le30$, and found $\mathrm{Re}\,g\ge0.050$ and $|2\sigma(k_c)-\sigma(2k_c)|\ge1.35$ at all of them. The bifurcation is thus supercritical at all these points, and we expect no hysteresis close to threshold. This is a local statement: away from onset different saturated states can coexist (Sec.~\ref{sec:results}), and at the corners of the marginal curve, where two bands are simultaneously critical, one needs coupled amplitude equations.

\begin{table}[t]
\caption{Check of the Landau coefficient. At marginal points $(\alpha_c,\beta)$ with critical wave number $k_c$, we compare $1/g_r$ and $g_i/g_r$ from Eq.~(\ref{eq:g}), with $g_r=\mathrm{Re}\,g$ and $g_i=\mathrm{Im}\,g$, with $|A|^2/\varepsilon$ and $[c-c(k_c)]k_c/\varepsilon$ from exact traveling waves at $\varepsilon\simeq(1$--$2)\times10^{-4}$.}
\label{tab:landau}
\setlength{\tabcolsep}{2.5pt}
\begin{tabular}{ccccccc}
\hline
$\alpha_c$ & $\beta$ & $k_c$ & $1/g_r$ & Newton & $g_i/g_r$ & Newton\\
\hline
4.9139 & 7 & 0.4668 & 2.7072 & 2.7052 & $-0.0949$ & $-0.0946$\\
13.2743 & 7 & 0.2664 & 7.6913 & 7.6849 & 1.6850 & 1.6828\\
5.1558 & 5.1558 & 0.5466 & 1.9956 & 1.9950 & 0 & 0\\
4.8783 & 20 & 0.4732 & 2.6120 & 2.6102 & $-0.0612$ & $-0.0610$\\
8.7622 & 20 & 0.4482 & 3.0372 & 3.0348 & 0.2450 & 0.2444\\
9.8472 & 20 & 0.1793 & 13.827 & 13.801 & $-3.7473$ & $-3.7420$\\
\hline
\end{tabular}
\end{table}

\section{Numerical results}
\label{sec:results}

We now compare these predictions with numerical simulations of Eq.~(\ref{eq:model}), performed as described in Appendix~\ref{app:numerics}.

\subsection{Phase diagram}

\begin{figure}[t]
\includegraphics[width=\columnwidth]{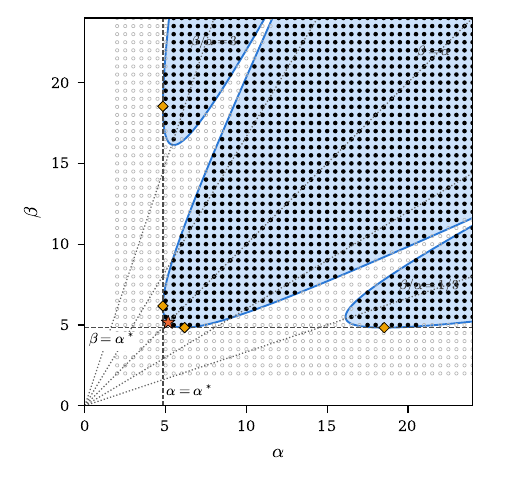}
\caption{Phase diagram. Shaded: linearly unstable region; solid line: marginal curve. Dots: simulations with $L=256$, filled (open) when a pattern develops (does not develop). Dashed lines: $\alpha=\alpha^*$ and $\beta=\alpha^*$. Diamonds: tips $(\alpha^*,\beta_n)$ and $(\beta_n,\alpha^*)$ of the main region and of the first tongues. Dotted line: symmetric kernel, $\alpha=\beta$, with the threshold $\lambda_s$ (star).}
\label{fig:phase}
\end{figure}

Figure~\ref{fig:phase} shows the outcome of $1035$ simulations on a grid of step $0.5$ in $2\le\alpha\le\beta\le24$ (mirrored to $\alpha>\beta$), in domains of length $L=256$ integrated up to $t=1000$ from $u=1$ plus white noise of standard deviation $10^{-4}$. We classify a run as patterned when the standard deviation of $u$ at $t=1000$ exceeds its initial value. Since perturbations decay when the homogeneous state is stable, this criterion detects the instability even before saturation; for growth rates above $0.02$ all patterned runs had peak-to-peak amplitudes larger than $0.9$. The outcome agrees with the linear criterion, evaluated on the wave numbers $k=2\pi n/L$ allowed by the domain, in $99.3\%$ of the cases, and the seven disagreements have growth rates below $3\times10^{-3}$, too small to amplify the noise within the simulated time. As we can see in Fig.~\ref{fig:phase}, no patterns form below $\alpha=\alpha^*$ or $\beta=\alpha^*$, and the tongues and stable windows follow the construction of Sec.~\ref{sec:region}.

\subsection{Drifting patterns}

\begin{figure*}[t]
\includegraphics[width=\textwidth]{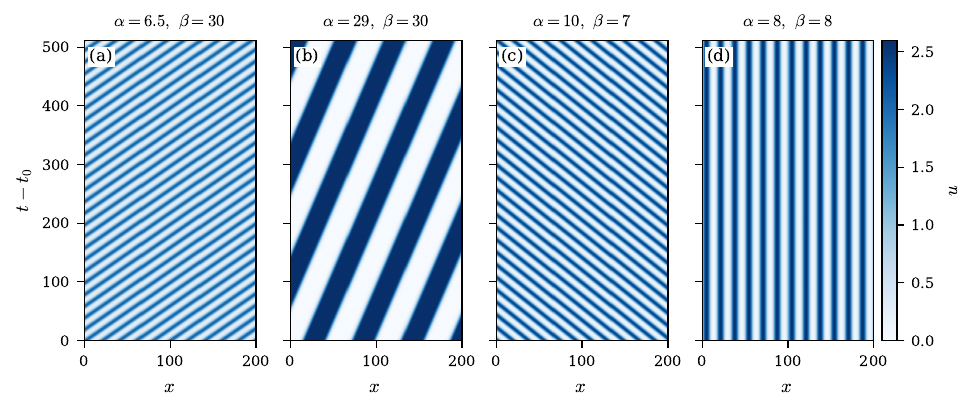}
\caption{Space--time diagrams of saturated patterns ($L=512$, only $0\le x\le200$ shown, after a transient $t_0\simeq2500$). (a) $\alpha=6.5$, $\beta=30$: two unstable bands; the system selects the band $k\simeq0.32$, which drifts with $c=0.991$. (b) $\alpha=29$, $\beta=30$: two commensurate bands, $c=0.293$. (c) $\alpha=10$, $\beta=7$: single band, $c=-0.856$. (d) $\alpha=\beta=8$: stationary pattern.}
\label{fig:spacetime}
\end{figure*}

Figure~\ref{fig:spacetime} shows space--time diagrams of saturated states. For $\alpha=\beta$ the pattern is stationary [Fig.~\ref{fig:spacetime}(d)]. In all the asymmetric cases we examined, the long-time state is a periodic pattern that travels rigidly: all its harmonics move with the same velocity, which coincides with Eq.~(\ref{eq:cexact}) evaluated on the final profile to within $10^{-7}$. The patterns are strongly nonlinear, with depleted regions ($u\lesssim0.25$) between peaks with $u\simeq2$--$3$, and mean densities $\avg{u}\simeq1.06$--$1.4$, as required by Eq.~(\ref{eq:mean}).

With two unstable bands, linear theory cannot tell which pattern the system reaches. For $\alpha=6.5$, $\beta=30$ the two bands have similar growth rates ($0.055$ at $k\simeq0.32$ and $0.052$ at $k\simeq0.52$) and opposite phase velocities. From eight random initial conditions the system always selects the first band, $k_s=0.319$, and the pattern drifts to the right with $c=0.991$ [Fig.~\ref{fig:spacetime}(a)]. When we seed a small perturbation with $k=0.515$, instead, the system reaches an equally stable pattern that drifts to the left with $c=-0.292$, close to the linear value $-0.291$. The two patterns coexist for the same parameters, and the initial condition decides the direction of motion. For $\alpha=29$, $\beta=30$ the two bands are commensurate ($k_2\simeq3k_1$), and different realizations of the noise lead to patterns with $k_s=0.110$ ($c=0.293$) and $k_s=0.098$ ($c=0.247$). These velocities differ from $c(k_s)$ by $12\%$ and $24\%$, while Eq.~(\ref{eq:cexact}) holds to within $10^{-8}$.

\subsection{Drift velocity}

\begin{figure}[t]
\includegraphics[width=\columnwidth]{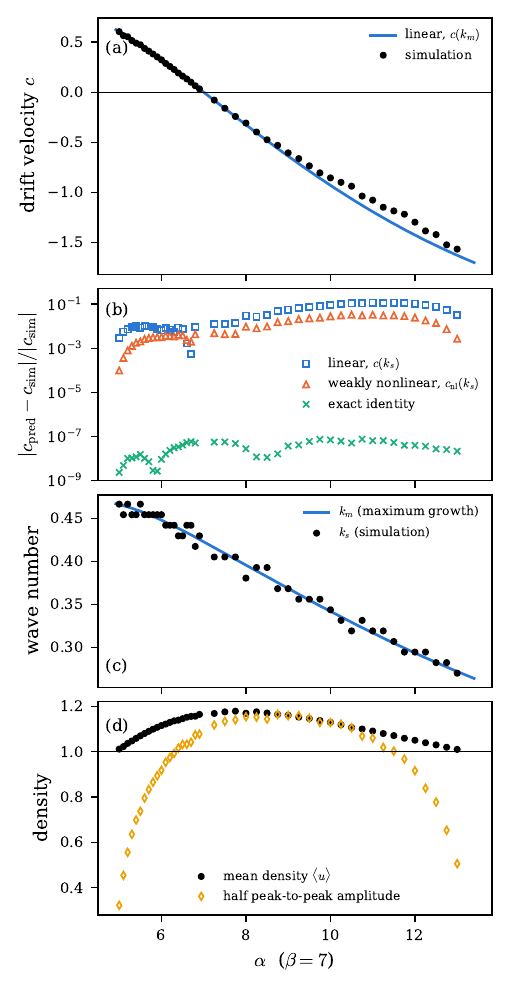}
\caption{Saturated patterns for $\beta=7$ ($L=512$, random initial conditions). (a) Drift velocity: simulations (dots) and $c(k_m)$ (line). (b) Relative error of $c(k_s)$, of $c_{\rm nl}(k_s)$, Eq.~(\ref{eq:cnl}), and of Eq.~(\ref{eq:cexact}) evaluated on the numerical profile. (c) Selected wave number $k_s$ and most unstable wave number $k_m$. (d) Mean density and half the peak-to-peak amplitude.}
\label{fig:speed}
\end{figure}

To test the predictions quantitatively, we fixed $\beta=7$ and varied $\alpha$ across the unstable interval $4.914<\alpha<13.274$, from random initial conditions in domains of length $L=512$. Figure~\ref{fig:speed} shows the results. The velocity changes sign at $\alpha=\beta$ and lies between $-1.57$ and $0.60$, and $k_s$ stays within $0.012$ (the spacing $2\pi/L$) of $k_m$. The linear velocity $c(k_s)$ has relative errors of $4\%$ on average and up to $11\%$ in the middle of the interval, where the patterns are most nonlinear and their higher harmonics largest. The weakly nonlinear velocity $c_{\rm nl}(k_s)$ reduces the error to $1.2\%$ on average and $3.3\%$ at most, even far from threshold, and Eq.~(\ref{eq:cexact}) reproduces the measured velocity to within $10^{-7}$. The mean density and the amplitude vanish continuously at both thresholds, as expected from a supercritical bifurcation, and are largest ($\avg{u}\simeq1.18$, peak-to-peak amplitude $\simeq2.3$) where the growth rate is largest.

\begin{figure}[t]
\includegraphics[width=\columnwidth]{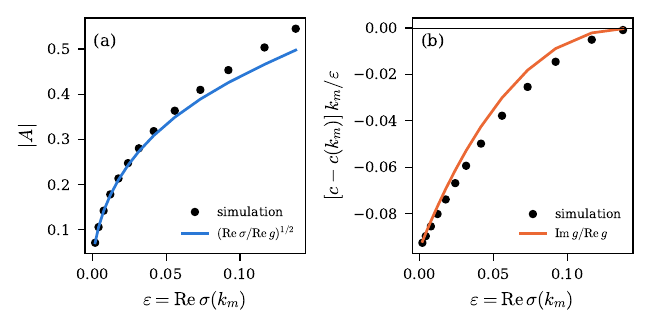}
\caption{Weakly nonlinear theory near the threshold $\alpha=4.914$ ($\beta=7$), with $\varepsilon=\mathrm{Re}\,\sigma(k_m)$. (a) Amplitude of the fundamental harmonic. (b) Normalized velocity correction compared with $\mathrm{Im}\,g/\mathrm{Re}\,g$.}
\label{fig:wnl}
\end{figure}

Close to the lower threshold we seeded the mode $k_m$ in domains of length $L=80\pi/k_m$, to avoid the uncertainty of wave-number selection. Figure~\ref{fig:wnl}(a) shows that the amplitude follows $|A|=(\mathrm{Re}\,\sigma/\mathrm{Re}\,g)^{1/2}$, with a relative deviation that decreases linearly with $\varepsilon$ and is $0.16\%$ at $\varepsilon=1.9\times10^{-3}$. The mean density follows Eq.~(\ref{eq:amp}) within about $1\%$ for $\varepsilon\le0.14$. The normalized velocity correction $[c-c(k_m)]k_m/\varepsilon$ [Fig.~\ref{fig:wnl}(b)] tends to $\mathrm{Im}\,g/\mathrm{Re}\,g$: at the smallest $\varepsilon$ we obtain $-0.0925$, against $-0.0919$ from Eq.~(\ref{eq:cnl}).

\subsection{Invasion fronts}

Finally, we let a localized population invade an empty domain. The leading edge of the population sees only the linear growth $u_t=u_{xx}+u$, so the invasion fronts are pulled and their speed is $c^*=2$ in both directions, independent of the kernel~\cite{vansaarloos2003,genieys2006,hasik2016}. The measured speeds are $2.002\pm0.002$, consistent with the value $c^*=2.005$ of the discretized problem once we account for the logarithmic delay of pulled fronts.

\begin{figure*}[t]
\includegraphics[width=\textwidth]{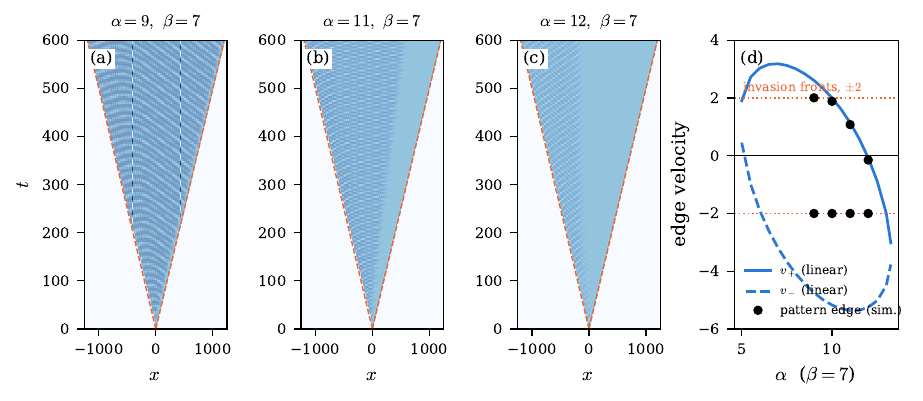}
\caption{Invasion of empty space for $\beta=7$. (a)--(c) Space--time diagrams for $\alpha=9$, $11$ and $12$; dashed lines: $x=\pm2t$. (a) The pattern stays attached to both fronts. (b) A wedge of homogeneous population opens behind the right front. (c) The patterned region recedes from the right front. (d) Spreading velocities $v_\pm$, Eq.~(\ref{eq:saddle}), and measured velocities of the pattern edges (dots); dotted lines: invasion speeds $\pm2$.}
\label{fig:fronts}
\end{figure*}

Behind the fronts, the homogeneous state $u=1$ is itself unstable, and the pattern spreads into it with the linear spreading velocities $v_\pm$ given by the saddle-point conditions~\cite{vansaarloos2003}
\begin{equation}
\frac{d\sigma}{dk}(k^*) + i v = 0,\qquad \mathrm{Re}\left[\sigma(k^*) + i k^* v\right]=0,
\label{eq:saddle}
\end{equation}
with complex $k^*$; $v_+$ ($v_-$), with $\mathrm{Im}\,k^*>0$ ($<0$), describes the right (left) edge of a localized perturbation. The behavior of the patterned region is due to the competition of two speeds. On the one hand, the population advances at $c^*=2$; on the other hand, the pattern advances into the homogeneous population at $v_\pm$. For $\alpha=\beta=8$, $v_\pm=\pm4.14$, and the pattern forms right behind both fronts. For asymmetric kernels the two edges differ, and Fig.~\ref{fig:fronts}(d) shows $v_\pm$ for $\beta=7$. When $v_+>2$ and $v_-<-2$ the patterned region stays attached to both fronts [Fig.~\ref{fig:fronts}(a)]. When $0<v_+<2$ the pattern cannot keep up with the right front, and a growing wedge of homogeneous population opens behind it [Fig.~\ref{fig:fronts}(b)]. When $v_+<0$ ($\alpha\gtrsim11.94$), both edges move to the left, the instability is convective in the laboratory frame, and the patterned region recedes from the right front [Fig.~\ref{fig:fronts}(c)]; an analogous regime with both edges moving to the right exists for $\alpha\lesssim5.15$. The measured edge velocities, $1.88$, $1.09$ and $-0.14$ for $\alpha=10$, $11$ and $12$, lie somewhat below the linear values $2.00$, $1.14$ and $-0.07$. This is due to the slow algebraic convergence of pulled edges~\cite{vansaarloos2003}: for $\alpha=10$, fits over successive time windows give $1.76$, $1.84$ and $1.89$.

\section{Discussion and conclusions}
\label{sec:conclusions}

We have analyzed the nonlocal FKPP equation with the simplest competition kernels, made of Dirac deltas. A single shifted delta destabilizes the homogeneous state when the interaction distance exceeds $\alpha_c\simeq2.79$ diffusion lengths. For the three-delta kernel, which depends only on the two interaction distances, we obtained the necessary condition $\min(\alpha,\beta)>\alpha^*\simeq4.835$, the sufficient condition $\min(\alpha,\beta)>13.46$, and an explicit construction of the marginal curve, whose tongues have parabolic tips and whose stable windows are bounded. When the kernel is asymmetric the patterns drift, without any advection, with a velocity set by the selected wave number. Two exact identities relate the mean density and the drift velocity to the pattern profile, and the Landau equation, whose coefficient we checked with exact traveling waves, describes the amplitude and the velocity near onset. The simulations confirmed these predictions and showed two further non-trivial behaviors: patterns that drift in opposite directions coexist for the same parameters, and during an invasion the patterned region may stay attached to the front, lag behind it or recede from it, as the linear spreading velocities predict.

Several ecological systems have the two ingredients of the model, a characteristic interaction distance and a preferred direction. The clearest case is banded vegetation on gentle slopes in arid regions. The vegetated bands capture the runoff from the bare soil upslope~\cite{valentin1999}, so a plant competes for water mostly with its uphill neighbors, and the speed of the upslope migration of the bands depends on their wavelength~\cite{deblauwe2012,pintoramos2023}. Models usually explain this migration through the explicit advection of water~\cite{klausmeier1999,pintoramos2023}, and nonlocal models with anisotropic kernels explain the orientation of the bands~\cite{lefever1997}. Within our model the asymmetry of the competition alone makes the bands drift, with a velocity that depends on the wave number. In subalpine fir forests, bands of dead and regenerating trees travel in the direction of the prevailing wind, with a period of about $60$ years~\cite{sprugel1976,iwasa1991}, although there the interaction also includes facilitation (shelter). Shading~\cite{bhandari2023} and the downstream depletion of nutrients in streams~\cite{newbold1981} define other asymmetric interactions at a finite distance. The prey-depletion halo around seabird colonies, which extends beyond $150$~km~\cite{ashmole1963,weber2021}, and the Janzen--Connell effect, which makes seedling recruitment peak away from the parent tree~\cite{janzen1970,terborgh2020}, correspond instead to symmetric, ring-shaped kernels.

There is however a caveat: these systems are two dimensional, their interactions extend over a finite width and, in plants, diffusion only represents short-range seed dispersal, so a quantitative comparison requires extending the model. The analytical results rest on the point-like kernel, and we characterized the nonlinear behaviors far from onset numerically. The methods extend directly to unequal weights of the three deltas, $\Khat=w_0+w_1e^{ik\alpha}+w_2e^{-ik\beta}$, and to deltas smeared over a finite width, which would connect the model with extended kernels. The natural next steps are the two-dimensional version of the model, the single-delta kernel, whose patterns are much more nonlinear, and the dynamics of the domain walls between coexisting patterns that drift in opposite directions.

\section*{Acknowledgements}

MIS is a member of CONICET and UNCPBA. MNK is a member of CONICET, Instituto Balseiro and CNEA.

\section*{Supplementary material}
An interactive simulator of Eq.~(\ref{eq:model}) with the three-delta
kernel, where the reader can vary $\alpha$ and $\beta$ and watch the
patterns form and drift in real time, is available at
\url{https://github.com/ignaciosimoy/three-delta-kernel-simulator}.

\appendix

\section{Parabolic tips}
\label{app:tongues}

Let $f(k;\alpha,\beta)=\mathrm{Re}\,\sigma(k)$ and $G(\alpha,\beta)=\max_kf$. At $(\alpha^*,\beta_n)$ the maximum is at $k^*=\theta^*/\alpha^*$, with $\cos(k^*\beta_n)=-1$, and the tangency conditions give $\cos\theta^*=-3k^{*2}$ and $\sin\theta^*=6k^*/\alpha^*$. By the envelope theorem, $\partial_\alpha G=(k^*/3)\sin\theta^*>0$ and $\partial_\beta G=(k^*/3)\sin(k^*\beta_n)=0$. The second derivative includes the displacement of the maximizer, $\partial^2_\beta G=f_{\beta\beta}-f_{k\beta}^2/f_{kk}$, with $f_{\beta\beta}=-k^{*2}/3$, $f_{k\beta}=-k^*\beta_n/3$ and $f_{kk}=-2-\theta^{*2}-\beta_n^2/3$, so that
\begin{equation*}
\partial^2_\beta G=-\frac{k^{*2}}{3}\,\frac{2+\theta^{*2}}{2+\theta^{*2}+\beta_n^2/3}.
\end{equation*}
On the marginal curve $\alpha-\alpha^*=O[(\beta-\beta_n)^2]$, so to leading order $G\simeq\partial_\alpha G\,(\alpha-\alpha^*)+\tfrac12\partial^2_\beta G\,(\beta-\beta_n)^2$; the mixed term is of higher order and produces the tilt of the tongues. Setting $G=0$ and using $k^*/\sin\theta^*=\alpha^*/6$ we obtain Eq.~(\ref{eq:parabola}).

\section{Landau coefficient}
\label{app:landau}

With $u=1+v$, Eq.~(\ref{eq:model}) becomes $\partial_t v = \mathcal{L}v - v\,(K*v)$, where $\mathcal{L}v=\partial_x^2v-K*v$ has eigenvalues $\sigma(k)$ on $e^{ikx}$. Since the kernel is real, $\Khat(-k)=\Khat(k)^*$, and the quadratic term evaluated on $v_1=Ae^{ikx}+\text{c.c.}$ is
\begin{equation*}
v_1(K*v_1) = A^2\Khat(k)\,e^{2ikx} + 2\,\mathrm{Re}\,\Khat(k)\,|A|^2 + \text{c.c.}
\end{equation*}
The uniform component obeys $\dot v_0 = -v_0 - 2\,\mathrm{Re}\,\Khat(k)|A|^2$, and the second harmonic $\dot B=\sigma(2k)B-\Khat(k)A^2$. Both are damped and follow $A$ adiabatically; since $A^2\propto e^{2\sigma(k)t}$, this gives Eq.~(\ref{eq:slaved}). The cubic terms resonant with $e^{ikx}$ come from $v_0\,(K*Ae^{ikx})+Ae^{ikx}\,(K*v_0)$ and from $Be^{2ikx}\,(K*A^*e^{-ikx})+A^*e^{-ikx}\,(K*Be^{2ikx})$:
\begin{multline*}
\left[v(K*v)\right]_{e^{ikx}} = v_0A\left[\Khat(k)+1\right] \\ + BA^*\left[\Khat(k)^*+\Khat(2k)\right].
\end{multline*}
Since the nonlinearity enters with a minus sign, $\dot A=\sigma(k)A-[v(K*v)]_{e^{ikx}}$, and substituting Eq.~(\ref{eq:slaved}) we obtain
\begin{multline*}
\dot A=\sigma(k)A-\Big\{-2\,\mathrm{Re}\,\Khat(k)\left[1+\Khat(k)\right]\\+b_2\left[\Khat(k)^*+\Khat(2k)\right]\Big\}|A|^2A,
\end{multline*}
which is Eq.~(\ref{eq:landau}) with $g$ given by Eq.~(\ref{eq:g}). With $A=|A|e^{i\psi}$, the stationary amplitude is $|A|^2=\mathrm{Re}\,\sigma/\mathrm{Re}\,g$ and $\dot\psi=\mathrm{Im}\,\sigma-\mathrm{Im}\,g\,|A|^2$. Since $v\propto e^{i(kx+\psi)}=e^{ik(x-c_{\rm nl}t)}$, the velocity is $c_{\rm nl}=-\dot\psi/k$, which gives Eq.~(\ref{eq:cnl}).

\section{Numerical method}
\label{app:numerics}

We integrate Eq.~(\ref{eq:model}) in periodic domains with a Fourier pseudo-spectral method, computing the shifted terms exactly through the multiplier $\Khat(k)$, so that $\alpha$ and $\beta$ need not be multiples of the grid spacing. We treat diffusion exactly and the reaction term with the fourth-order exponential time-differencing Runge--Kutta scheme (ETDRK4)~\cite{coxmatthews2002,kassam2005}, with $\Delta x=0.25$ and $\Delta t=0.1$--$0.2$. With $\Delta t=0.1$ the scheme reproduces the growth rate and phase velocity of a seeded mode to nine significant digits. It is worth mentioning that low-order schemes can be misleading close to threshold: an explicit first-order treatment of the reaction term shifts the growth rate by $O(\Delta t\,|\Khat|^2)$, which for $\Delta t=0.05$ is comparable to the growth rates of the near-threshold patterns of Sec.~\ref{sec:results}. Unless otherwise stated, simulations start from $u=1$ plus white noise of amplitude $10^{-4}$--$10^{-3}$. We measure the drift velocity from the phase of the dominant Fourier mode, and $k_s$ from the dominant peak of the spatial spectrum.

To locate the marginal curve, we compute $\max_k\mathrm{Re}\,\sigma$ on a grid of $4\times10^3$--$4\times10^4$ points in $(0,1/\sqrt3]$, refined with Brent's method, bracket its sign changes along $\alpha$ at fixed $\beta$, and refine them to a tolerance of $10^{-9}$. For Fig.~\ref{fig:tongues} we trace Eq.~(\ref{eq:phasecurve}) on a grid of step $5\times10^{-3}$, refine each point with Newton's method, map it with Eq.~(\ref{eq:param}), and keep it when $|\max_k\mathrm{Re}\,\sigma|<10^{-6}$. All the marginal points obtained by root finding satisfy Eq.~(\ref{eq:phasecurve}) to within $5\times10^{-6}$. We obtain the corners by solving $f=\partial_kf=0$ at two wave numbers for $(\alpha,\beta,k_1,k_2)$.

To check the Landau coefficient we compute exact traveling waves, $U(z)=a_0+\sum_{n=1}^{24}[a_n\cos(nk z)+b_n\sin(nk z)]$ with the phase fixed by $b_1=0$. We solve $U''+cU'+U[1-(K*U)]=0$ for the coefficients and $c$ with a Newton--Powell method, projecting the residual on the same Fourier modes, and reach residuals below $10^{-13}$.

For the invasion fronts we use finite differences ($\Delta x=0.25$) with
fourth-order Runge--Kutta time stepping ($\Delta t=0.02$) in a periodic
domain of length $L=2600$, which keep $u=0$ exactly ahead of the front. We locate the edge of the patterned region as the outermost point, at more than $40$ from the invasion fronts, where the standard deviation of $u$ over a moving window of length $20$ exceeds $0.1$, and fit its position linearly for $350<t<590$. Changing the window length by a factor of $4$, the threshold between $0.05$ and $0.2$, the distance to the fronts between $20$ and $80$, and the fitting interval changes the velocities by less than $0.03$, except when the detection locks onto the invasion front or, for $\alpha=10$ and the lowest threshold, onto the perturbations growing ahead of the edge. We compute $v_\pm$ by solving Eqs.~(\ref{eq:saddle}) for $(\mathrm{Re}\,k^*,\mathrm{Im}\,k^*,v)$ from about $400$ initial guesses, and take the largest (smallest) velocity with $\mathrm{Im}\,k^*>0$ ($<0$).

Finally, for the single-delta kernel the density minima become extremely small, and we integrate the equation for $w=\ln u$, $\partial_tw=\partial_x^2w+(\partial_xw)^2+1-K*e^{w}$, with a pseudo-spectral integrating-factor scheme ($\Delta t=0.01$, $L=256$, $N=2048$, 2/3 dealiasing). For $\alpha=3$ it reproduces the results obtained in the variable $u$.


\begin{thebibliography}{99}

\bibitem{murray} J. D. Murray, \emph{Mathematical Biology I: An Introduction}, 3rd ed. (Springer, New York, 2002).

\bibitem{britton1990} N. F. Britton, Spatial structures and periodic travelling waves in an integro-differential reaction-diffusion population model, SIAM J. Appl. Math. \textbf{50}, 1663 (1990).

\bibitem{gourley2000} S. A. Gourley, Travelling front solutions of a nonlocal Fisher equation, J. Math. Biol. \textbf{41}, 272 (2000).

\bibitem{fuentes2003} M. A. Fuentes, M. N. Kuperman, and V. M. Kenkre, Nonlocal interaction effects on pattern formation in population dynamics, Phys. Rev. Lett. \textbf{91}, 158104 (2003).

\bibitem{fuentes2004} M. A. Fuentes, M. N. Kuperman, and V. M. Kenkre, Analytical considerations in the study of spatial patterns arising from nonlocal interaction effects, J. Phys. Chem. B \textbf{108}, 10505 (2004).

\bibitem{clerc2005} M. G. Clerc, D. Escaff, and V. M. Kenkre, Patterns and localized structures in population dynamics, Phys. Rev. E \textbf{72}, 056217 (2005).

\bibitem{maruvka2006} Y. E. Maruvka and N. M. Shnerb, Nonlocal competition and logistic growth: Patterns, defects, and fronts, Phys. Rev. E \textbf{73}, 011903 (2006).

\bibitem{pigolotti2007} S. Pigolotti, C. L\'opez, and E. Hern\'andez-Garc\'{\i}a, Species clustering in competitive Lotka-Volterra models, Phys. Rev. Lett. \textbf{98}, 258101 (2007).

\bibitem{genieys2006} S. Genieys, V. Volpert, and P. Auger, Pattern and waves for a model in population dynamics with nonlocal consumption of resources, Math. Model. Nat. Phenom. \textbf{1}, 63 (2006).

\bibitem{berestycki2009} H. Berestycki, G. Nadin, B. Perthame, and L. Ryzhik, The non-local Fisher--KPP equation: travelling waves and steady states, Nonlinearity \textbf{22}, 2813 (2009).

\bibitem{piva2021} G. G. Piva, E. H. Colombo, and C. Anteneodo, Interplay between scales in the nonlocal FKPP equation, Chaos Solitons Fractals \textbf{153}, 111609 (2021).

\bibitem{fisher1937} R. A. Fisher, The wave of advance of advantageous genes, Ann. Eugen. \textbf{7}, 355 (1937).

\bibitem{kpp1937} A. N. Kolmogorov, I. G. Petrovsky, and N. S. Piskunov, \'Etude de l'\'equation de la diffusion avec croissance de la quantit\'e de mati\`ere et son application \`a un probl\`eme biologique, Bull. Univ. Moscou, S\'er. Int. A \textbf{1}, 1 (1937).

\bibitem{hutchinson1948} G. E. Hutchinson, Circular causal systems in ecology, Ann. N.Y. Acad. Sci. \textbf{50}, 221 (1948).

\bibitem{ruan2006} S. Ruan, Delay differential equations in single species dynamics, in \emph{Delay Differential Equations and Applications}, edited by O. Arino, M. L. Hbid, and E. Ait Dads (Springer, Berlin, 2006), p.~477.

\bibitem{hasik2016} K. Hasik, J. Kopfov\'a, P. N\'ab\v{e}lkov\'a, and S. Trofimchuk, Traveling waves in the nonlocal KPP-Fisher equation: Different roles of the right and the left interactions, J. Differ. Equations \textbf{260}, 6130 (2016).

\bibitem{jin2026} Z. Jin and T. Zhou, Spreading speeds for nonlocal Fisher--KPP equations with time-dependent asymmetric kernels, arXiv:2606.15226 (2026) (preprint).

\bibitem{crosshohenberg1993} M. C. Cross and P. C. Hohenberg, Pattern formation outside of equilibrium, Rev. Mod. Phys. \textbf{65}, 851 (1993).

\bibitem{vansaarloos2003} W. van Saarloos, Front propagation into unstable states, Phys. Rep. \textbf{386}, 29 (2003).

\bibitem{coxmatthews2002} S. M. Cox and P. C. Matthews, Exponential time differencing for stiff systems, J. Comput. Phys. \textbf{176}, 430 (2002).

\bibitem{kassam2005} A.-K. Kassam and L. N. Trefethen, Fourth-order time-stepping for stiff PDEs, SIAM J. Sci. Comput. \textbf{26}, 1214 (2005).

\bibitem{valentin1999} C. Valentin, J.-M. d'Herb\`es, and J. Poesen, Soil and water components of banded vegetation patterns, Catena \textbf{37}, 1 (1999).

\bibitem{deblauwe2012} V. Deblauwe, P. Couteron, J. Bogaert, and N. Barbier, Determinants and dynamics of banded vegetation pattern migration in arid climates, Ecol. Monogr. \textbf{82}, 3 (2012).

\bibitem{pintoramos2023} D. Pinto-Ramos, M. G. Clerc, and M. Tlidi, Topological defects law for migrating banded vegetation patterns in arid climates, Sci. Adv. \textbf{9}, eadf6620 (2023).

\bibitem{klausmeier1999} C. A. Klausmeier, Regular and irregular patterns in semiarid vegetation, Science \textbf{284}, 1826 (1999).

\bibitem{lefever1997} R. Lefever and O. Lejeune, On the origin of tiger bush, Bull. Math. Biol. \textbf{59}, 263 (1997).

\bibitem{sprugel1976} D. G. Sprugel, Dynamic structure of wave-regenerated \emph{Abies balsamea} forests in the north-eastern United States, J. Ecol. \textbf{64}, 889 (1976).

\bibitem{iwasa1991} Y. Iwasa, K. Sat\=o, and S. Nakashima, Dynamic modeling of wave regeneration (Shimagare) in subalpine \emph{Abies} forests, J. Theor. Biol. \textbf{152}, 143 (1991).

\bibitem{bhandari2023} S. K. Bhandari, E. J. Veneklaas, L. McCaw, R. Mazanec, K. Whitford, and M. Renton, Investigating above- vs. below-ground competition by accounting for azimuth of competitors in native eucalypt forests, For. Ecol. Manage. \textbf{542}, 121103 (2023).

\bibitem{newbold1981} J. D. Newbold, J. W. Elwood, R. V. O'Neill, and W. Van Winkle, Measuring nutrient spiralling in streams, Can. J. Fish. Aquat. Sci. \textbf{38}, 860 (1981).

\bibitem{ashmole1963} N. P. Ashmole, The regulation of numbers of tropical oceanic birds, Ibis \textbf{103b}, 458 (1963).

\bibitem{weber2021} S. B. Weber, A. J. Richardson, J. Brown, M. Bolton, B. L. Clark, B. J. Godley, E. Leat, S. Oppel, L. Shearer, K. E. R. Soetaert, N. Weber, and A. C. Broderick, Direct evidence of a prey depletion ``halo'' surrounding a pelagic predator colony, Proc. Natl. Acad. Sci. USA \textbf{118}, e2101325118 (2021).

\bibitem{janzen1970} D. H. Janzen, Herbivores and the number of tree species in tropical forests, Am. Nat. \textbf{104}, 501 (1970).

\bibitem{terborgh2020} J. Terborgh, At 50, Janzen--Connell has come of age, BioScience \textbf{70}, 1082 (2020).

\end{thebibliography}
\end{document}